\documentclass{ptephy_v1}
\preprintnumber{KEK-TH-xxxx, J-PARC-TH-xxxx} 
\usepackage{hyperref}
\usepackage{graphicx,amsmath,amssymb,wrapfig}
\usepackage{caption}

\allowdisplaybreaks[2]
\usepackage{multirow}
\def\thetat{\frac{\theta}{2}}

\begin{document}
\title{Study of {\boldmath $N \Omega$} dibaryons using \\ a quantum-computing method}
\author{
\name{S. Kumano}{1,2,3,4}
}
\address{
\affil{1}{$^1$Department of Mathematics, Physics, and Computer Science,
              Faculty of Science,\\ \ Japan Women's University,          
              Mejirodai 2-8-1, Bunkyo-ku, Tokyo 112-8681, Japan} \\ 
\affil{2}{$^2$KEK Theory Center,
             Institute of Particle and Nuclear Studies,\\ \ 
             High Energy Accelerator Research Organization (KEK),
             Oho 1-1, Tsukuba, 305-0801, Japan} \\ 
\affil{3}{$^3$Quark Matter Research Center,
            Institute of Modern Physics, Chinese Academy of Sciences,\\ \ 
            Lanzhou, 730000, China}\\
\affil{4}{$^4$Southern Center for Nuclear Science Theory,
            Institute of Modern Physics, Chinese Academy of\\ \  Sciences,
            Huizhou, 516000, China}
}  

\begin{abstract}
As an application of quantum computing to exotic hadrons,
$N \Omega$ dibaryons are investigated by using phenomenological 
potentials describing the $N$ and $\Omega$ interaction.
This work is not intended to show a supremacy 
of quantum computers over the classical ones, 
and it should be considered as the first step toward 
a possible application to the exotic-hadron field.
We test the applicability of the variational quantum eigensolver (VQE) method,
which has been used as an established tool for studying quantum many-body systems
by quantum computers, with a unitary coupled-cluster (UCC) method 
for molecular exotic hadrons by taking the $N\Omega$ dibaryons 
$n\Omega^-$ and $p\Omega^-$ as an example.
The binding energies are calculated by using the VQE method with the UCC.
As for the basis wave functions, harmonic-oscillator wave functions
are used in the variational method. The binding energies of 
the $N \Omega$ dibaryon systems, $n\Omega^-$ and $p\Omega^-$,
are calculated as a function of the oscillator frequency $\omega$ 
using two- and three-qubit quantum circuits with variational parameters.
The numerical calculations are done by using two simulators, blueqat and Qiskit.
For appropriate $\omega$ values, it is possible that realistic binding energies
could be obtained for the $N \Omega$ dibaryons $n\Omega^-$ 
and $p\Omega^-$. However, the calculated binding energies depend much on $\omega$
and the number of the qubits, so that improvements of the analysis method 
are needed to use the quantum computers for exotic hadron systems.
\end{abstract}

\subjectindex{D32, A61}

\maketitle

\section{Introduction}
\label{intro}

Operation of current computers is based on the classical electromagnetism
in physics, so that it is often called ``classical" computers 
in discussing quantum computers. As an index to show their performance 
development, the Moore's law has been often used. 
It is an empirical law that the number of transistors 
in an integrated circuit doubles in about 18 months \cite{Moore-1965},
and it steadily increases even now \cite{Moore-now}.
This law has been realized because the minimum processing size 
in silicon wafers becomes smaller year by year.
The International Business Machines Corporation (IBM)
developed a 2\,nm chip on a 300\,nm silicon wafer in 2021 
\cite{ibm-chip}, and progress has been made toward a 1\,nm-range chip.
The distance of 1\,nm (10\,{\AA}) is close to the size of atomic systems.
It means that the transistor may not necessarily work properly
as expected in future. This fact suggests that the Moore's law may not be
valid in future and the classical computer performance could saturate,
although there is a room to extend the integrated circuit
toward the third dimension \cite{3D-transisitors}. 
The performance limit of classical computers
is already clear in the clock frequency and the single thread 
performance as their saturations as years pass.
This is why quantum computers are attractive as future computers.
As for qubit hardwares, various methods have been developed
such as superconducting quantum circuits \cite{superconducting},
ion-trap methods \cite{ion-trap}, optical methods \cite{photon},
and so on.
The quantum-computer version of the Moore's law could be indicated
by the number of qubits and the coherence time, and they are improved
steadily in recent years.

A wide range of applications are expected for the quantum computers
in the fields of finance, security, traffic, automobile, 
network technology, and so on. However, applications to 
science are still limited, such as in particle and nuclear physics
\cite{particle-nuclear-qcs}.
Because of the quantum nature of the quantum computers, 
it is likely that the quantum computers have much advantage
over the classical computers in calculating quantum many-body systems. 
Scientists started investigating molecular systems in quantum chemistry
by the quantum computers 
\cite{Seely-2012,Taube-2006,google-omalley-2016,Tranter-2018,AcArdle-2020}; 
however, such studies are still limited
in the small systems, and needless to say, 
the quantum supremacy over the classical computations 
has not been attained yet by using the current quantum computers
in such topics. In any case, hadronic many-body systems
are similar to the molecular chemistry in handling bound systems,
so the same techniques can be used in both fields.
In fact, such quantum-computing techniques were applied 
for nuclear and hadronic bound systems 
\cite{Dumitrescu-2018,Gallimore-2023}.

There are more than four hundred hadrons now \cite{pdg-2026},
and most of them are described by the basic quark model. 
However, even just after the original quark-model proposal in 1964, 
there were discussions on possible exotic hadrons which do not fit 
into the $qqq$ and $q\bar q$ categories of baryons and mesons, 
respectively \cite{quark-model,sk-book,heavy-quark-review}.
In the low mass region of 1 GeV, there are exotic hadron candidates 
such as $f_0 (980)$, $a_0 (980)$ \cite{f0-a0},
and $\Lambda (1405)$ \cite{lambda1405}, which have been investigated 
for a long time. Instead of global observables such as spins, parities,
masses, and decay widths, their internal configurations could be clarified
more clearly by high-energy processes by using the properties
of generalized parton distributions (GPDs),
the constituent counting rule in perturbative
quantum chromodynamics (QCD), and fragmentation functions
\cite{lambda1405,gpd-exotic,ff-exotic}.

On the exotic-hadron physics, it is fortunate that there have been 
experimental reports on such candidates for the last 20 years, 
especially on heavy-quark hadrons from KEK-B and LHCb experiments. 
The recent era is the renaissance of the quark model for describing 
new hadron properties with heavy quarks.
Some of these exotic hadrons could be considered as hadron molecules
instead of compact multiquark bound states. A typical example
of such hadron molecules is a long-standing dibaryon. 
For example, the $H$-dibaryon was proposed by using the MIT bag model
in 1977 \cite{H-dibaryon}. Other dibaryon candidates are $N\Omega$ systems,
namely $n \Omega^-$ and $p \Omega^-$.
Such resonances could exist according to the constituent quark model
because the Pauli exclusion does not work for constituent quarks
and the color-magnetic interaction is attractive 
in the $^5 S_2$ channel \cite{quark-models}.
The $N\Omega$ interactions were also investigated by meson exchanges
and short-range contact interactions \cite{meson-ex-2018}.
For describing hadron molecules directly from
quantum chromodynamics (QCD), lattice QCD methods have been developed
and their results are becoming more and more accurate.
In particular, the HAL QCD (Hadrons to Atomic nuclei from Lattice QCD) 
collaboration has been providing 
valuable information on hadron molecules, including
the dibaryon candidates, by showing possible hadron interactions
in the potential form.
This collaboration suggested 
$n\Omega^-$ and $p\Omega^-$ bound states with the binding energies
1.54 MeV and 2.46 MeV, respectively \cite{hal-qcd-N-Omega-2019}.
On the other hand, the STAR experiment indicated a 27 MeV 
$p\Omega^-$ bound state by the measurement of $p\Omega^-$ 
correlation function in heavy-ion collisions \cite{STAR-2019},
so that further studies are needed for determining
the precise binding energies of the $N\Omega$ systems.
In future, this topic could be investigated at J-PARC
by using an $\Omega$ beam \cite{J-PARC-th, J-PARC-p85}.

In this work, we investigate the binding energies of the 
of the $N\Omega$ dibaryons based on 
this molecular picture as an application of quantum computations.
It should be noted that it is not the purpose
of this research to show the quantum supremacy over
classical computer calculations at this primitive stage
of hardware and software situations.
It may be attained in future.
Instead, this work is intended to test 
a 2-qubit or 3-qubit variational quantum eigensolver (VQE) method
together with harmonic-oscillator wave functions
for the molecular exotic hadrons by taking the $N\Omega$ dibaryons
as an example.
The VQE formalism has been developed especially
for studying fermion bound systems, so that it is straightforward 
to apply it to the $N\Omega$ bound states.
This paper consists of the following.
The basic formalism of our quantum computation method is 
introduced in Sec.\,\ref{qc}.
Then, the analysis method is explained
for calculating the binding energies of the 
of $N\Omega$ systems by a quantum-computation method
in Sec.\,\ref{analysis}.
Numerical results are shown in Sec.\,\ref{results}, and 
they are summarized in Sec.\,\ref{summary}.

\section{Basic formalism for quantum computation of bound systems}
\label{qc}

A basic formalism is explained in this section 
on the second quantization and the Jordan-Wigner transformation
for using quantum computers to study quantum many-body systems
of fermions.

\subsection{Second quantization}
\label{2nd-quantization}

In order to use quantum computers \cite{Seely-2012,Taube-2006,google-omalley-2016}
for calculating spectroscopy of bound systems,
the Hamiltonian needs to be second quantized. 
Let us consider a fermionic system with $n$ single-particle states,
and we write a Fock space spanned by the fermionic basis states
\cite{Fetter-Walecka,Altland-Simons}
\begin{align}
| \, f_1 \cdots f_n \, \rangle
= \big ( a_1^\dagger \big ) ^{f_1} \cdots
  \big ( a_n^\dagger \big ) ^{f_n}  | \, 0 \, \rangle ,
\label{eqn:fermionic-state}
\end{align}
defined by acting the creation operators on the vacuum $| \, 0 \, \rangle$.
We may note that there is a notation difference, for example
in Refs.\,\cite{Seely-2012,Coleman-2015}
where the state is denoted as
$ | \, f_n \cdots f_1 \, \rangle
= \big ( a_1^\dagger \big ) ^{f_1} \cdots
  \big ( a_n^\dagger \big ) ^{f_n}  | \, 0 \, \rangle $
instead of Eq.\,(\ref{eqn:fermionic-state}).
Here, $f_i \, (1\le i \le n)=0$ or 1 is the occupation number in the state $i$.
The state of Eq.\,(\ref{eqn:fermionic-state}) 
is called the occupation-number basis.
Fermion creation and annihilation operators
$a_j^\dagger$, $a_j$ ($1 \le j \le n$)
act on the states as
\begin{align}
& a_j^\dagger \, | \, f_1 \cdots f_{j-1} \, 0 \, f_{j+1} \cdots f_n \, \rangle
= (-1)^{\sum_{i=1}^{j-1} f_i} \,
| \, f_1 \cdots f_{j-1} \, 1 \, f_{j+1} \cdots f_n \, \rangle ,
\label{eqn:creation-a-dagger-1}
\\
& a_j^\dagger \, | \, f_1 \cdots f_{j-1} \, 1 \, f_{j+1} \cdots f_n \, \rangle 
   = 0,
\label{eqn:creation-a-dagger-2}
\\[+0.05cm]
& a_j \, | \, f_1 \cdots f_{j-1} \, 1 \, f_{j+1} \cdots f_n \, \rangle
= (-1)^{\sum_{i=1}^{j-1} f_i} \,
| \, f_1 \cdots f_{j-1} \, 0 \, f_{j+1} \cdots f_n \, \rangle ,
\label{eqn:annihilation-a-1}
\\
& a_j \, | \, f_1 \cdots f_{j-1} \, 0 \, f_{j+1} \cdots f_n \, \rangle
   = 0 .
\label{eqn:annihilation-a-2}
\end{align}
Here, the phase factors are introduced because of
the fermionic antisymmetry depending on the occupation numbers below $j$.
For the state convention of Eq.\,(\ref{eqn:fermionic-state}), the phase factor
is $(-1)^{\sum_{i=1}^{j-1} f_i}$, namely by the occupation numbers below $j$.
Fermionic anti-commutation relations indicate 
the anti-commutation relations for the creation and annihilation operators:
\begin{align}
\{ \, a_i, \, a_j \, \} = \{ \, a_i^\dagger, \, a_j^\dagger \, \} = 0, \ \ 
\{ \, a_i, \, a_j^\dagger \, \} = \delta_{ij} ,
\label{eqn:anti-commutation}
\end{align}
where the anti-commutation is defined by
$\{ A, B \} = AB+BA$.
The occupation-number operator $\hat n_i$ of the state $i$ is given by
\begin{align}
\hat n_i = a_i ^\dagger a_i, \ \ 
\hat n_i | \, f_1 \cdots f_i \cdots f_n \, \rangle  
= f_i  | \, f_1 \cdots f_i \cdots f_n \, \rangle .
\label{eqn:occupation}
\end{align}


We consider a nonrelativistic bound system, 
so that its Hamiltonian is expressed 
by the kinetic energy $T$ and the potential energy $V$
of the bound system as
\begin{align}
H = T + V .
\label{eqn:h1}
\end{align}
This Hamiltonian is expressed in the second quantized form 
in terms of the fermion creation 
and annihilation operators
as \cite{Fetter-Walecka,Altland-Simons}:
\begin{align}
H & 
   = \sum_{i,j}  T_{ij}\, a_i^\dagger \, a_j
    + \frac{1}{2} \sum_{i,j,k,l}  V_{ij,kl} \,
    a_i^\dagger \, a_j^\dagger \, a_l \, a_k ,
\label{eqn:h2}
\end{align}
where the matrix elements of the kinetic and potential energy terms are 
given by the wave functions $\psi_i$ as
\begin{align}
\! \! \! 
T_{ij} & = \langle \, i \,   | \, T \, | \, j \, \rangle 
       = \int d^3 r \, \psi_i^\dagger (\vec r \,) 
            \, T (\vec r\,) \, \psi_j (\vec r \,),
\nonumber \\
\! \! \! 
V_{ij,kl} & = \langle \, i \, j \, | \, V \, | \, k \, l \, \rangle 
      = \int d^3 r_1 d^3 r_2 \, \psi_i^\dagger (\vec r_1 \,) \, 
        \psi_j^\dagger (\vec r_2 \,) \, V (\vec r_1, \vec r_2) \, 
        \psi_k (\vec r_1 \,) \, \psi_l (\vec r_2 \,) .
\label{eqn:TV-matrix}
\end{align}
Here, the two-body interactions are considered in the bound system,
and $V_{ij,kl}$ is a direct, rather than antisymmetrized,
two-body matrix element.
The two-body interaction is assumed to be symmetric
under the exchange of the two particles.
The factor $1/2$ in Eq.\,(\ref{eqn:h2}) avoids 
the double counting of the particle pairs.

\subsection{Jordan-Wigner transformation}
\label{Jordan-Wigner}

Next, we need to transform the fermion operators to spin operators,
so that the bound state problem is solved by quantum computers.
Jordan and Wigner noticed that the spin-up and down states can be
considered as empty and occupied fermion states \cite{Jordan-Wigner}.
Using this idea, we write the Hamiltonian of Eq.\,(\ref{eqn:h2}) 
for quantum-computer calculations.

For the mapping to qubits, we introduce spin-1/2 operators
represented by the Pauli spin matrices:
\begin{align}
\vec s = \frac{1}{2} \vec\sigma, \ \ 
\sigma_x = 
\begin{pmatrix} 
\  0  &  1    \ \   \\
\  1  &  0    \ \   \\
\end{pmatrix} , \ 
\sigma_y = 
\begin{pmatrix} 
\  0  &  -i    \ \   \\
\  i  &   0    \ \   \\
\end{pmatrix} , \ 
\sigma_z = 
\begin{pmatrix} 
\  1  &   0    \ \   \\
\  0  &  -1    \ \   \\
\end{pmatrix} .
\label{eqn:Pauli-spin}
\end{align}
These operators describe the two-level qubit states
associated with the occupation of each fermionic mode
and they do not necessarily represent the physical spin of the fermions.
Spin-raising and lowering operators are 
\begin{align}
& s_+ \equiv s_x + i s_y
= \frac{1}{2} \left (  \sigma_x + i \sigma_y  \right )
=
\begin{pmatrix} 
\  0  &  1    \ \   \\
\  0  &  0    \ \   \\
\end{pmatrix} , 
\nonumber \\
& s_- \equiv s_x - i s_y
= \frac{1}{2} \left (  \sigma_x - i \sigma_y  \right )
=
\begin{pmatrix} 
\  0  &  0    \ \   \\
\  1  &  0    \ \   \\
\end{pmatrix} , 
\label{eqn:spin+-}
\end{align}
and they act on the spin-up and down states as
\begin{align}
s_- | \, \uparrow \, \rangle = | \, \downarrow \, \rangle , \ \ 
s_+ | \, \downarrow \, \rangle = | \, \uparrow \, \rangle .
\label{eqn:spin+-act}
\end{align}

Fermions have similarity with the spin-1/2 states
in the sense that fermion states are expressed 
by the empty state $| \, 0 \, \rangle $ and
occupied one $| \, 1 \, \rangle $, whereas
the spin states are shown by
the spin-up state $| \! \uparrow \, \rangle $
and the down one $| \! \downarrow \, \rangle $.
Therefore, there could be a correspondence between their states as
\begin{alignat}{3}
& & \text{Fermion states:\ } & \,
\ | \, 0 \, \rangle =
\begin{pmatrix} 
\  1   \ \   \\
\  0   \ \   \\
\end{pmatrix} , & &
\ | \, 1 \, \rangle =
\begin{pmatrix} 
\  0   \ \   \\
\  1   \ \   \\
\end{pmatrix} ,
\nonumber \\
\Longleftrightarrow \ \ 
& & \text{Spin-1/2 states:} & \,
\ | \uparrow \, \rangle ,  & & \ | \downarrow \, \rangle  .
\label{eqn:fermion-spin}
\end{alignat}
The relations corresponding to Eq.\,(\ref{eqn:spin+-act}) are written as
\begin{align}
a \, | \, 1 \, \rangle = | \, 0 \, \rangle , \ \ 
a^\dagger \, | \, 0 \, \rangle = | \, 1 \, \rangle ,
\label{eqn:fermion-act}
\end{align}
by using the creation and annihilation operators.
These correspondences in Eqs.\,(\ref{eqn:spin+-act}),
(\ref{eqn:fermion-spin}), and (\ref{eqn:fermion-act})
suggest that the creation and annihilation operators $a_i^\dagger$
and $a_i$ seem to be simulated by the spin raising and lowering 
operators $s_{i+}$ and $s_{i-}$. However, it is not so simple
if we consider that the spin operators satisfy 
the anti-commutation relation 
$ \{ s_{i+}, s_{j-} \} = 2 s_{i+} s_{j-} \, (i \ne j) $,
whereas the fermion operators satisfy 
$ \{ a_{i}^\dagger, a_{j} \} = 0\, (i \ne j) $.

This issue is solved by considering the application of 
the creation operator $a_j^\dagger$ on the many-fermion state
of Eq.\,(\ref{eqn:creation-a-dagger-1}) with the phase factor 
$(-1)^{\sum_{i=1}^{j-1} f_i} $, which originates from 
the fermionic anti-commutation relations.
Let us define the many-spin state in the same way with 
the many-fermionic system of Eq.\,(\ref{eqn:fermionic-state}) as
\begin{align}
| \, \lambda_1 \cdots \lambda_n \, \rangle
& =  \big ( s_{1-} \big ) ^{\lambda_1} \cdots
   \big ( s_{n-} \big ) ^{\lambda_n}  | \, \uparrow \cdots \uparrow \, \rangle 
\nonumber \\
& =  | \, \lambda_1 \, \rangle_1 \otimes \cdots \otimes | \, \lambda_n \, \rangle_n \,,
\label{eqn:spin-state}
\end{align}
where $\lambda_i=0,\, 1$ with the relations
\begin{align}
| \, \lambda_i=0 \, \rangle_i = | \, \uparrow \, \rangle_i , \ \ \ 
| \, \lambda_i=1 \, \rangle_i = | \, \downarrow \, \rangle_i .
\end{align}
If an operator $S_j^\dagger$ satisfies a similar equation 
to Eq.\,(\ref{eqn:creation-a-dagger-1}) as
\begin{align}
& S_{j}^\dagger \, 
| \, \lambda_{1} \cdots \lambda_{j-1} \, 0 \, 
     \lambda_{j+1} \cdots \lambda_n \, \rangle
\nonumber \\
& \ \ \ 
 = (-1)^{\sum_{i=1}^{j-1} \lambda_i} \,
| \, \lambda_1 \cdots \lambda_{j-1} \, 1 \, 
      \lambda_{j+1} \cdots \lambda_n \, \rangle ,
\label{eqn:creation-s-dagger-1}
\end{align}
it is a proper one to satisfy the fermionic anti-commutations.
The operator $S_j^\dagger$ reproduces the action of
the fermionic creation operator.
For flipping the spin from $\uparrow$ to $\downarrow$
of the $j$-th spin,  
the operator $s_{j-}$ is necessary.
Equation (\ref{eqn:creation-s-dagger-1}) indicates that the phase factor
$(-1)^{\sum_{i=1}^{j-1} \lambda_i}$ is required in addition.
Namely, if there is an $\downarrow$ state between 
$1$ and $j-1$, the $-1$ factor should be multiplied.
Such a phase factor is obtained by applying 
the $z$-component of the Pauli spin matrix by noting the relations
\begin{align}
\sigma_{iz} \, | \, \uparrow \, \rangle_i 
=  | \, \uparrow \, \rangle_i  , \ \ 
\sigma_{iz} \, | \, \downarrow \, \rangle_i
= - | \, \downarrow \, \rangle_i  .
\label{eqn:sigma-z-operator}
\end{align}
Therefore, the spin operator $S_{j}^\dagger$ of 
Eq.\,(\ref{eqn:creation-s-dagger-1}) and its Hermite conjugate $S_j$
are given by
\begin{align}
S_{j}^\dagger
    = \left( \prod_{i=1}^{j-1} \sigma_{iz} \right)  s_{j-},
\ \ \ 
S_{j}
    = \left( \prod_{i=1}^{j-1} \sigma_{iz} \right) s_{j+}.
\label{eqn:creation-annilation-spin}
\end{align}
The operator $S_j$ has the relation
\begin{align}
& S_{j} \, 
| \, \lambda_{1} \cdots \lambda_{j-1} \, 1 \, 
     \lambda_{j+1} \cdots \lambda_n \, \rangle
\nonumber \\
& \ \ \ 
 = (-1)^{\sum_{i=1}^{j-1} \lambda_i} \,
| \, \lambda_1 \cdots \lambda_{j-1} \, 0 \, 
      \lambda_{j+1} \cdots \lambda_n \, \rangle ,
\label{eqn:annihilation-s-1}
\end{align}
These operators have expected anti-commutation relations for
fermions like Eq.\,(\ref{eqn:anti-commutation}) as
\begin{align}
\{ \, S_i, \, S_j \, \} =0, \ \ 
\{ \, S_i^\dagger, \, S_j^\dagger \, \} = 0, \ \ 
\{ \, S_i, \, S_j^\dagger \, \} = \delta_{ij} .
\label{eqn:anti-commutation-2}
\end{align}
The mapping between
the fermionic creation and annihilation operators
and the corresponding spin operators 
is called the Jordan-Wigner transformation:
\begin{align}
a_j^\dagger \rightarrow 
\left( \prod_{i=1}^{j-1} \sigma_{iz} \right) s_{j-} ,
\ \ \ 
a_j \rightarrow 
\left( \prod_{i=1}^{j-1} \sigma_{iz} \right) s_{j+} .
\label{eqn:Jordan-Wigner-1}
\end{align}

\subsection{Translations to qubit states by the Jordan-Wigner transformation}
\label{translations}

In order to simulate fermionic bound systems given by the Hamiltonian,
we need to translate the quantum basis states to the qubit states
 \cite{Tranter-2018,AcArdle-2020}.
For $n$ quantum states, $n$ qubits are assigned.
Since constituents are fermions, 
each state is singly occupied or empty.
Namely, the occupation numbers are zero or one. 
If a state is empty, we assign the qubit state $| \, 0 \, \rangle$,
whereas the occupied qubit state is $| \, 1 \, \rangle$.
If the system has $n$ quantum states and only the first one 
is occupied, the system state is written as
$| \,  1 \, 0 \cdots \, 0 \, \rangle$.

The occupation-number basis vector $| \, f_1 \cdots f_n \, \rangle$
could be mapped into the qubit states of quantum computers as
\begin{align}
| \, f_1 \cdots f_n \, \rangle 
\to | \, q_1 \, \rangle \otimes \cdots \otimes 
| \, q_n \, \rangle ,
\label{eqn:occupation-cubit}
\end{align}
where 
\begin{align}
q_i = f_i \ (=0 \text{ or } 1),
\label{eqn:qi=fi}
\end{align}
by storing the occupation information ($f_i$)
into the qubit $| \, q_i \, \rangle $.
This qubit-state ordering of Eq.\,(\ref{eqn:occupation-cubit})
is the same as the one of Eq.\,(\ref{eqn:fermionic-state}).
Each single-particle mode is either empty or occupied by
one fermion, so that its occupation number is either zero or one
due to the Pauli exclusion principle.
This encoding method is called the occupation-number basis.

For quantum simulations of fermionic systems, one-qubit creation
and annihilation operators $Q^\dagger$ and $Q$ are introduced
so as to satisfy the relations \cite{Seely-2012}
\begin{alignat}{2}
& Q^\dagger \, | \, 0 \, \rangle = | \, 1 \, \rangle , &  \ \ \ 
& Q^\dagger \, | \, 1 \, \rangle = 0 , 
\nonumber \\
& Q \, | \, 0 \, \rangle = 0 , \ \  &
& Q \, | \, 1 \, \rangle = | \, 0 \, \rangle .  \ \ \ 
\label{eqn:Q-hat+-}
\end{alignat}
Then, these operators are expressed by $X$ and $Y$ gates,
which are Pauli spin matrices, 
$\sigma_x = X$ and $\sigma_y = Y$ as
\begin{align}
Q^\dagger & = | \, 1 \, \rangle   \langle  \, 0 \, |
\equiv \frac{1}{2} \left ( X - i Y \right ) ,
\nonumber \\
Q & = | \, 0 \, \rangle   \langle  \, 1 \, |
\equiv \frac{1}{2} \left ( X + i Y \right ) .
\label{eqn:sigma-xy}
\end{align}
Due to the corresponding relation of Eq.\,(\ref{eqn:fermion-spin}),
the operators $Q^\dagger$ and $Q$ correspond 
to the spin lowering and raising operators, respectively.
In the same way, $\sigma_z$ should be replaced 
by the $Z$ gate $\sigma_z = Z$
in considering the Jordan-Wigner transformation from 
Eq.\,(\ref{eqn:Jordan-Wigner-1}):
\begin{align}
&
a_j^\dagger 
\rightarrow Z_{1} \otimes \cdots \otimes Z_{j-1} \otimes \frac{1}{2} (X_j - i Y_j) ,
\nonumber \\
&
a_j
\rightarrow Z_{1} \otimes \cdots \otimes Z_{j-1}\otimes\frac{1}{2} (X_j + i Y_j) ,
\label{eqn:Jordan-Wigner-2}
\end{align}
where the identity operators are assumed on other qubits 
and they are not explicitly shown.
The fermion states, fermion or qubit operators, 
and occupation numbers are listed in Table \ref{tab:Mappings} 
\cite{AcArdle-2020}
for $n=3$.

\vspace{-0.50cm}
\begin{table*}[h!]
\small
\renewcommand{\arraystretch}{1.5}
\caption{Mappings of the Jordan-Wigner scheme for $n=3$.
$Q_i$ and $Q_i^\dagger$ are the one-qubit annihilation 
and creation operators, respectively.}
\label{tab:Mappings}
\centering
\begin{tabular}
{|c|c|c|}
\hline
\ & \ Fermion \    & \ Jordan-Wigner \ \\
\hline
\ Fermion state \ & \ \ \ $c_1^{F}  | 1 0 0 \rangle 
                   + c_2^{F}  | 0 1 0 \rangle 
                   + c_3^{F}  | 0 0 1 \rangle $ \  &
              \ \ \ $c_1^{JW} | 1 0 0 \rangle 
                   + c_2^{JW} | 0 1 0 \rangle 
                   + c_3^{JW} | 0 0 1 \rangle $ \  
\\
\hline
\multirow{3}{*}{Fermion/Qubit operators} 
      & \ $a_1$, \ \ $a_1^\dagger$   & \ $Q_1$, \ \ $\ \ \ \ Q_1^\dagger$ \ 
\\
\ \   & \ $a_2$, \ \ $a_2^\dagger$   & \ $Z_1 Q_2$, \ \ $\ Z_1 Q_2^\dagger$ \ 
\\
\ \   & \ $a_3$, \ \ $a_3^\dagger$   & \ $Z_1 Z_2 Q_3 $ \ \ $Z_1 Z_2 Q_3^\dagger $ \ 
\\
\hline
\ Number operators \ & \ $\hat n_i = a_i^\dagger a_i$ \ 
                     & \ $Q_i^\dagger Q_i = | 1 \rangle \langle 1 |_i =\frac{1-Z_i}{2}$ \  
\\
\hline
\end{tabular}
\end{table*}
\normalsize
\vspace{-0.50cm}


\section{Analysis method}
\label{analysis}

\begin{wrapfigure}[9]{r}{0.30\textwidth}
 \vspace{-0.70cm}
\begin{center}
   \includegraphics[width=3.3cm]{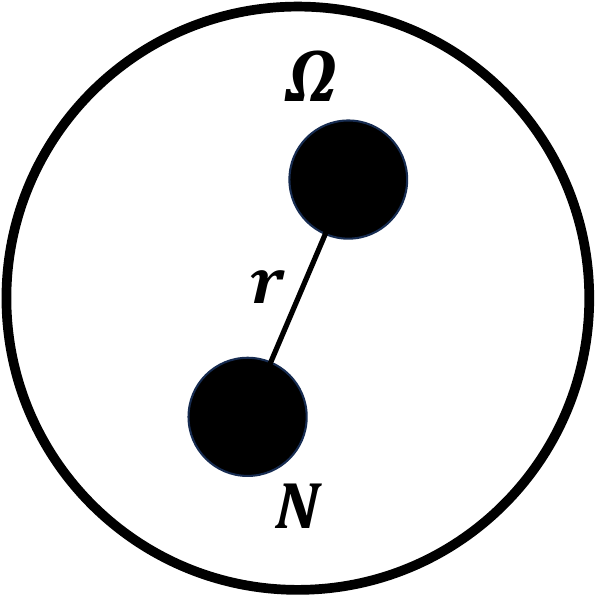}
\end{center}
\vspace{-0.2cm}
\caption{$N \Omega$ dibaryon.}
\label{fig:TCC-molecule}
\vspace{-0.00cm}
\end{wrapfigure}

The analysis method is explained first by introducing the $N\Omega$
dibaryon as a fermionic two-body molecular bound state
as shown in Fig.\,\ref{fig:TCC-molecule}.
Then, the analysis method of the quantum computation is discussed.
Since the variational method is used for finding the $N\Omega$ energies,
harmonic-oscillator wave functions are introduced as basis functions,
and matrix elements are calculated analytically
for kinetic energies and numerically for potential energies, separately.
By taking a realistic potential between $N$ and $\Omega$,
the second-quantized Hamiltonian is shown. 
Creation and annihilation operators are then converted 
the Pauli spin operators by using the Jordan-Wigner transformation
to handle the problem by the quantum computer.

\subsection{$N\Omega$ dibaryons as fermionic two-body molecular bound states}
\label{Tcc}

For the quantum computing of bound systems, one first needs to specify
the fermion interaction $V(r)$ in Eq.\,(\ref{eqn:TV-matrix}).
According to a lattice QCD estimate by the HAL QCD collaboration
\cite{hal-qcd-N-Omega-2019}, 
the potential between the proton ($p$) and $\Omega^-$ is approximated by
exponential functions, a Yukawa-type interaction, and a Coulomb term as
\begin{align}
V(r) = b_1 e^{-b_2 r^2} + b_3 \left ( 1- e^{-b_4 r^2}  \right )^n 
                              \left ( \frac{e^{-m_\pi r}}{r} \right )^2
                        - \frac{\alpha}{r} ,
\label{eqn:vr}
\end{align}
with the parameter values and the pion mass as
\begin{alignat}{4}
n     & = 1, \ \ & \ 
m_\pi & = 146\,\text{MeV} , \ \  & \ 
t/a   & =12, \ &
      & 
\nonumber\\
b_1 & = - 313\,\text{MeV}, \ \ &   
b_2 & = 81.7\,/\text{fm}^2, \ \  &
b_3 & = - 252\,\text{MeV}\cdot\text{fm}^2  , \ \ \ & 
b_4 & = 0.85 \,/\text{fm}^2  ,
\label{eqn:vr-parameters}
\end{alignat}
by taking the $t/a=12$ set.
The potential between the neutron ($n$) and $\Omega^-$ is given
by Eq.\,(\ref{eqn:vr}) without the Coulomb-interaction term ($-\alpha/r$).

\subsection{Harmonic-oscillator wave functions in the variational method}
\label{3D-harmonic}

As for the basis wave functions used in the variational analysis,
the wave functions for the three dimensional (3D) harmonic-oscillator 
potential $V=\mu \omega^2 r^2/2$ are used. 
Here, $\mu$ is the reduced mass of the two hadrons $N$ ($p$ or $n$) 
and $\Omega$, $\omega$ is the oscillator frequency,
and $\vec r$ is the relative coordinate between $N$ and $\Omega$.
The $\omega$ value is varied from $\omega = 0.001$ up to $4.0$ MeV
in the numerical analysis.
Of course, the potential of Eq.\,(\ref{eqn:vr})
is different from the harmonic oscillator 
in the molecular state of $N$ and $\Omega$; however,
they are just the basis functions in the variational method.
The advantage of such wave functions is that the analytical solution
is well known, so that it is easy to handle in analytical and numerical
calculations.

The harmonic-oscillator wave functions $\psi_{nl}(r)$ are given by 
the associated Laguerre polynomials $L_n^{l+1/2}$ as
\cite{Schwinger-book-2003,Binder-2016}
\begin{align}
\psi_{nl} (\vec r \,) = (-1)^n \sqrt{2 \, n!\over \Gamma(n+l+3/2) \, b^3} 
\left( \frac{r}{b} \right)^l e^{-\frac{r^2}{2b^2}}
L_n^{l+1/2} \left( \frac{r^2}{ b^2} \right) Y_{lm} (\theta,\phi) 
\equiv R_{nl}(r) Y_{lm} (\theta,\phi)
,
\label{eqn:wave-r}
\end{align}
where $R_{nl}(r)$ is the radial wave function,
$Y_{lm} (\theta,\phi)$ is the spherical harmonics
with the polar and azimuthal angles $\theta$ and $\phi$, respectively,
$n$ is the radial quantum number ($n=0,\, 1,\, 2,\, \cdots$),
$l$ is the orbital-angular-momentum quantum number,
$b$ is the oscillator length defined by $b =\sqrt{\hbar/(\mu\omega)}$.
Hereafter, the natural unit $\hbar=1$ is used in this paper.
The gamma function with the fractional integer is expressed by
the double factorial as
$\Gamma (n+l+3/2) = (2n+2l+1)!! \sqrt{\pi}/2^{n+l+1}$.
In our analysis, the associated Laguerre polynomials
$L_0^{1/2} (x)$,  $L_1^{1/2} (x)$, and $L_2^{1/2} (x)$
are used, and they are given as
\begin{align}
L_0^\alpha (x)  = 1, \ \ 
L_1^\alpha (x) = 1 + \alpha -x, \ \ 
L_2^\alpha (x)  = \frac{1}{2} \left [ (\alpha -x)^2 +3 \alpha -4x+2 \right ].
\end{align}

In calculating matrix elements of the kinetic energy, it is
more convenient to use the wave functions $\phi_{nl} (p)$
in the momentum space by the Fourier transformation:
\begin{align}
\phi_{nl} (\vec p\,) = \int d \vec r \, e^{i\vec p \cdot \vec r}
                       \psi_{nl} (\vec r \,) .
\end{align}
The exponential factor is written in terms of 
the spherical Bessel function $j_l (pr)$
and spherical harmonics $Y_{lm} (\theta,\phi)$ as
\cite{Jackson-book}
\begin{align}
e^{i\vec p \cdot \vec r}
= 4 \pi \sum_{l=0}^\infty i^l j_l (pr) \sum_{m=-l}^l 
    Y_{lm}^* (\theta,\phi) Y_{lm} (\theta_p,\phi_p) .
\end{align}
The spherical Bessel function is expressed by the Bessel function as
$j_l (pr) = \sqrt{\pi/(2pr)} J_{l+1/2} (pr)$.
Using the integral
\cite{Gradshteyn-Ryzhik-book}
\begin{align}
& \! \! 
\int_0^\infty dr \, r^{\nu+1} e^{-\beta r^2} L_n^\nu (\alpha r^2) J_\nu (pr)
= 2^{-\nu-1} \beta^{-\nu-n-1} (\beta -\alpha)^n p^\nu e^{-\frac{p^2}{4 \beta}}
          L_n^\nu \left [ \frac{\alpha p^2}{4 \beta (\alpha -\beta)} \right ] ,
\end{align}
we obtain
\begin{align}
\phi_{nl} (\vec p\,) 
& = i^l \sqrt{2 \, n! \, b^3\over \Gamma(n+l+3/2)}
 \left(kb\right)^l 
e^{-\frac{1}{2} b^2 k^2} L_n^{l+1/2}\left(k^2b^2\right)
Y_{lm} (\theta_p,\phi_p) .
\label{eqn:wave-p}
\end{align}

\subsection{Matrix elements of kinetic and potential energies for S states}
\label{kinetic-potential}

Using these momentum-space wave functions,
relations among the associated Laguerre polynomials
\begin{align}
x L_n^\alpha (x) & = (n+\alpha) L_n^{\alpha-1} (x) - (n+1) L_{n+1}^{\alpha-1} (x),
\nonumber \\
L_n^{\alpha-1} (x) & =  L_n^{\alpha} (x) -  L_{n-1}^{\alpha-1} (x) ,
\label{eqn:Ln-relations}
\end{align}
and an integral relation
\begin{align}
\int_0^\infty dx \, e^{-x} x^\alpha L_n^\alpha (x) L_m^\alpha (x) 
= \frac{\Gamma(\alpha+n+1)}{n!} \delta_{m,n},
\label{eqn:Ln-integral-1}
\end{align}
we obtain matrix elements of the kinetic energy $T=\vec p^{\,\, 2}/(2 \mu)$ as
\begin{align}
\langle \, m,\,l  \, | \, T \, | \, n,\, l \, \rangle
= \frac{\omega}{2} & \bigg [ \, (2n+l+3/2) \delta_{m,n} 
\nonumber \\[-0.20cm]
& 
- \sqrt {n(n+l+1/2)} \delta_{m+1,n}
- \sqrt{(n+1)(n+l+3/2)} \delta_{m-1,n} \, \bigg ] .
\label{eqn:matrix-T}
\end{align}
From this equation, the matrix elements of the kinetic energy 
with the S-state wave functions ($l=0$) are 
\begin{align}
\!
\langle \, m  \, | \, T \, | \, n \, \rangle
= \frac{\omega}{2} \left [ \, (2n+3/2) \delta_{m,n} 
- \sqrt {n(n+1/2)} \delta_{m+1,n}
- \sqrt{(n+1)(n+3/2)} \delta_{m-1,n} \, \right ] .
\label{eqn:matrix-T-l=0}
\end{align}

From Eq.\,(\ref{eqn:wave-r}), the S-state wave functions 
in the coordinate space are
\begin{align}
\psi_{n0} (\vec r \,)  = R_{n0} Y_{00} (\theta,\phi), \ \ 
R_{n0} = c_{n0} 
   e^{-{1\over 2}\left( \frac{r}{b}\right)^2} 
   L_n^{1/2} \left( \frac{r^2}{ b^2} \right) , \ \ 
c_{n0} = (-1)^n \sqrt{2 \, n!\over \Gamma(n+3/2) \, b^3} ,
\end{align}
Its expectation values for the potential are 
\begin{align}
\langle \, m  \, | \, V \, | \, n \, \rangle 
= \int_0^\infty  dr \, r^2 R_{m0}(r) V(r)  R_{n0}(r) ,
\label{eqn:matrix-V-l=0-a}
\end{align}
and this integral is evaluated numerically
by the Gauss quadrature with the harmonic-oscillator wave functions 
in Eq.\,(\ref{eqn:wave-r}) 
for the S states with $n=0,\,1,\,2$.

\subsection{Two-body bound state and the Jordan-Wigner transformation}
\label{two-body-Jordan-Wigner}

If the system Hamiltonian is given by one- and two-body interactions
($H_1$, $H_2$), using the creation and annihilation operators 
satisfying the anticommutation relations
\begin{align}
\{ a_p,a_q \}= \{ a^\dagger_p,a^\dagger_q \} =0 ,\ \ 
\{ a^\dagger_p,a_q \} = \delta_{p,q} ,
\label{eqn:a-adagar-commutations}
\end{align}
we write the Hamiltonian in the second-quantized form as
\begin{align}
& \! 
H =\sum_{p,q} H_{pq}^{(1)} a^\dagger_p a_q 
+ \frac{1}{2}\sum_{p,q,r,s} H_{pqrs}^{(2)} a^\dagger_p a_q^\dagger a_s a_r,
\nonumber \\
& \! 
H_{pq}^{(1)}  = \int d \vec{r} \, \phi^{\ast}_p(\vec{r}\,) H_1(\vec{r}\,)
              \psi_{q}(\vec{r}\,) , \ 
H_{pqrs}^{(2)} 
=   \int d\vec{r_1} d\vec{r_2} \,
\phi^{\ast}_p(\vec{r_1})\phi^{\ast}_q(\vec{r_2}) 
H_2(\vec{r_1},\vec{r_2}) \phi_r(\vec{r_1}) \phi_s(\vec{r_2}) .
\label{eqn:2nd-H}
\end{align}
In order to calculate quantum bound systems by quantum computers,
the creation and annihilation operators are converted to
the corresponding Pauli matrices so as to satisfy 
the anticommutation rules in Eq.\,(\ref{eqn:a-adagar-commutations})
by using the Jordan-Wigner transformation
\begin{align}
a^\dagger_p 
 = \left( \prod_{j=0}^{p-1}Z_j \right) \frac{1}{2}  (X_p - iY_p)  ,
\ \ 
a_p 
  = \left( \prod_{j=0}^{p-1}Z_j \right) \frac{1}{2}  (X_p + iY_p)  .
\label{eqn:creation11}
\end{align}
Then, the one- and two-body terms in the Hamiltonian are written
by the Pauli matrices as
\begin{align}
H_{pq}^{(1)} a^\dagger_p a_q & 
    = \frac{H_{pq}^{(1)}}{4} (X_q + iY_q)  \otimes Z_{q+1} 
         \otimes \cdots \otimes Z_{p-1} \otimes (X_p - iY_p) ,
\label{eqn:creation12}
\\
H_{pqrs}^{(2)} a^\dagger_p a^\dagger_q a_s a_r & 
    = \frac{H_{pqrs}^{(2)}}{16} (X_q - iY_q) \otimes Z_{q+1} 
          \otimes \cdots \otimes Z_{p-1} \otimes (X_p - iY_p)
\nonumber\\
& \ \hspace{0.9cm}
\otimes (X_r + iY_r) \otimes Z_{r+1} \otimes \cdots 
    \otimes  Z_{s-1} \otimes (X_s + iY_s) ,
\label{eqn:creation13}
\end{align}
for the case $p>q>s>r$.

For the nonrelativistic two-body bound state, it reduces 
to the one-body system by introducing the reduced mass $\mu$ and
the relative coordinate $\vec r$. Therefore, the two-body term
in Eq.\,(\ref{eqn:2nd-H}) does not exist, and the system is 
described by the Hamiltonian only with the one-body terms.
\begin{align}
 H  =\sum_{m,n=0}^{N-1} \langle \, m \, | \, T+V \, | \, n \, \rangle
     a^\dagger_m a_n .
\end{align}
After separating the center-of-mass motion, the two-body bound-state problem is
treated as a one-body problem in the relative coordinate. 
The Hamiltonian in this section is therefore the one for the relative motion.
Here, the creation and annihilation operators are on the single-particle modes
on the relative motion between $N$ and $\Omega$, and they are not the operators
on the individual nucleon and $\Omega$.
By the Jordan-Wigner transformation, the Hamiltonian is expressed
by the Pauli spin matrices as
\begin{align}
H  
&=\sum_{m,n=0}^{N-1} \langle \, m \, | \, T+V \, | \, n \, \rangle
 \frac{1}{2} \left ( \prod_{j=0}^{m-1}Z_j \right ) (X_m-iY_m) 
 \frac{1}{2} \left ( \prod_{j=0}^{n-1}Z_j \right ) (X_n+iY_n)
\nonumber\\
&=\sum_{m,n=0}^{N-1} \langle \, m \, | \, T+V \, | \, n \, \rangle
  (Z_0 Z_1 \cdots Z_{m-1}) \frac{1}{2}(X_m-iY_m) (Z_0 Z_1 \cdots Z_{n-1}) 
  \frac{1}{2}(X_n+iY_n) .
\end{align}
For $N=2$, the Hamiltonian becomes
\begin{align}
H(2) & = \langle \, 0 \, | \, T+V \, | \, 0 \, \rangle
    \frac{1}{2} (X_0-iY_0)\frac{1}{2}(X_0+iY_0)
  + \langle \, 0 \, | \, T+V \, | \, 1 \, \rangle
    \frac{1}{2}(X_0-iY_0)Z_0\frac{1}{2}(X_1+iY_1) 
\nonumber \\
& \ \hspace{1.00cm}
  + \langle \, 1 \, | \, T+V \, | \, 0 \, \rangle 
    Z_0\frac{1}{2}(X_1-iY_1)\frac{1}{2}(X_0+iY_0)
\nonumber \\
& \ \hspace{1.00cm}
  + \langle \, 1 \, | \, T+V \, | \, 1 \, \rangle
    Z_0\frac{1}{2}(X_1-iY_1) Z_0\frac{1}{2}(X_1+iY_1) .
\label{eqn:H2-50} 
\end{align}
For $N=3$, it is 
\begin{align}
& \! 
H(3)  = \langle \, 0 \, | \, T+V \, | \, 0 \, \rangle 
        \frac{1}{2}(X_0-iY_0)\frac{1}{2}(X_0+iY_0)
    +\langle \, 0 \, | \, T+V \, | \, 1 \, \rangle
        \frac{1}{2} (X_0-iY_0) Z_0\frac{1}{2} (X_1+iY_1)
\nonumber\\
& \ \ \hspace{-0.40cm}
    +\langle \, 0 \, | \, T+V \, | \, 2 \, \rangle
        \frac{1}{2} (X_0-iY_0)Z_0 Z_1\frac{1}{2} (X_2+iY_2)
    + \langle \, 1 \, | \, T+V \, | \, 0 \, \rangle Z_0
        \frac{1}{2}(X_1-iY_1)\frac{1}{2}(X_0+iY_0)
\nonumber\\
& \ \ \hspace{-0.40cm}
 +\langle \, 1 \, | \, T+V \, | \, 1 \, \rangle Z_0
        \frac{1}{2} (X_1-iY_1)Z_0\frac{1}{2} (X_1+iY_1)
 +\langle \, 1 \, | \, T+V \, | \, 2 \, \rangle Z_0
        \frac{1}{2} (X_1-iY_1)Z_0 Z_1\frac{1}{2} (X_2+iY_2)
\nonumber\\
& \ \ \hspace{-0.40cm}
 + \langle \, 2 \, | \, T+V \, | \, 0 \, \rangle Z_0 Z_1
        \frac{1}{2}(X_2-iY_2)\frac{1}{2}(X_0+iY_0)
 +\langle \, 2 \, | \, T+V \, | \, 1 \, \rangle 
          Z_0 Z_1\frac{1}{2} (X_2-iY_2)Z_0\frac{1}{2} (X_1+iY_1) 
\nonumber\\
& \ \  \hspace{-0.40cm}
 +\langle \, 2 \, | \, T+V \, | \, 2 \, \rangle 
          Z_0 Z_1\frac{1}{2} (X_2-iY_2)Z_0 Z_1\frac{1}{2} (X_2+iY_2) .
\label{eqn:H3-51} 
\end{align}

The spin-raising and lowering operators are defined in 
Eq.\,(\ref{eqn:spin+-}).
If $S_\pm$ are defined by
\begin{align}
S_\pm = \frac{1}{2} (X \pm i Y), 
\end{align}
they satisfy the relations 
\begin{align}
S_{\pm} Z = \mp s_{\pm}, \ \ Z S_{\pm} = \pm S_{\pm}, \ \ 
\{S_{\pm},Z\} = 0, \ \
S_\pm S_\mp = \frac{1}{2} (1 \pm Z) ,
\end{align}
where $\{A,B\}$ is the anti-commutation relation
$\{A,B\}= AB+BA$.
In the following expressions, we assume that the single-particle 
basis functions and the Hamiltonian are real, so that 
the matrix elements satisfy 
$ \langle \, m \, | \, T+V \, | \, n \, \rangle
= \langle \, n \, | \, T+V \, | \, m \, \rangle$.
Using these relations,
we have 
\begin{align}
H(2) & =\frac{1}{2} \langle \, 0 \, | \, T+V \, | \, 0 \, \rangle
+\frac{1}{2}  \langle \, 1 \, | \, T+V \, | \, 1 \, \rangle
-\frac{1}{2}  \langle \, 0 \, | \, T+V \, | \, 0 \, \rangle Z_0
\nonumber\\
& \ \ \ 
-\frac{1}{2} \langle \, 1 \, | \, T+V \, | \, 1 \, \rangle Z_1
+ \frac{1}{2} \langle \, 0 \, | \, T+V \, | \, 1 \, \rangle
(X_0X_1+Y_0Y_1),
\label{eqn:H2}\\
H(3) & =\frac{1}{2} \langle \, 0 \, | \, T+V \, | \, 0 \, \rangle
+\frac{1}{2}  \langle \, 1 \, | \, T+V \, | \, 1 \, \rangle
+\frac{1}{2}  \langle \, 2 \, | \, T+V \, | \, 2 \, \rangle
-\frac{1}{2}  \langle \, 0 \, | \, T+V \, | \, 0 \, \rangle Z_0
\nonumber\\
& \ \ \ 
-\frac{1}{2} \langle \, 1 \, | \, T+V \, | \, 1 \, \rangle Z_1
- \frac{1}{2} \langle \, 2 \, | \, T+V \, | \, 2 \, \rangle Z_2
+ \frac{1}{2} \langle \, 0 \, | \, T+V \, | \, 1 \, \rangle(X_0 X_1 +Y_0 Y_1)
\nonumber\\
& \ \ \ 
+ \frac{1}{2} \langle \, 1 \, | \, T+V \, | \, 2 \, \rangle(X_1 X_2 + Y_1 Y_2)
+ \frac{1}{2} \langle \, 0 \, | \, T+V \, | \, 2 \, \rangle(X_0 Z_1 X_2 +Y_0 Z_1 Y_2) .
\label{eqn:H3}
\end{align}
These are expressions used in calculating the energy of 
the two-body bound states.
Introducing the harmonic-oscillator wave functions, we calculate
the matrix elements 
$\langle \, m \, | \, T+V \, | \, n \, \rangle$
by the ``classical" computers, and 
the matrix elements of the Pauli spin terms 
by quantum-computer simulators by using the wave function
of the unitary coupled cluster method, where
variational parameters are contained, as explained 
in the next subsections. 

\subsection{Unitary coupled cluster method}
\label{UCC}

The harmonic-oscillator wave functions are taken as the basis
for studying the $N\Omega$ bound systems. The $N$-$\Omega$ potential
in Eq.\,(\ref{eqn:vr}) is different from the harmonic-oscillator
potential and a variational method needs to be developed
for obtaining the binding energies of the $N$-$\Omega$ systems
from the trial wave functions.
One of such ideas is the Unitary Coupled Cluster (UCC) method,
where the operator $U$ is written in the unitary form
\cite{Taube-2006,google-omalley-2016}
\begin{align}
| \Psi_{UCC} \rangle = U|\Psi_0\rangle , \ \ 
U = e^{T-T^\dagger}
\label{eqn:UCC}
\end{align}
where $T$ is the excitation operator and $\Psi_0$ indicates
the reference wave function, which is a harmonic-oscillator wave function
in our case. 
The excitation operator $T$ is expressed as
\begin{align}
T = \sum_{i,a}t_{ia}a^\dagger_a a_i
+\sum_{i,j,a,b}t_{i,j,a,b}a^\dagger_a a^\dagger_b a_j a_i+ \cdots ,
\label{eqn:T}
\end{align}
where the first term is on the one-particle excitations
the second one is on the two-particle excitations, 
$t_{ia}$ and $t_{i,j,a,b}$ are parameters,
and only the independent pairs are included in the summations ($i<j$, $a<b$).
The indices $i$ and $j$ indicate occupied states,
and $a$ and $b$ do unoccupied states, and $T$
describes excitations from the occupied states to unoccupied ones.
The Hermite conjugate operator $T^\dagger$ describes
opposite deexcitations. 
The UCC operator is expanded as 
$e^{T-T^\dagger} =1 + T-T^\dagger +(T-T^\dagger)^2/2! +\cdots$.
Products of excitation operators generate higher excitations,
even when the cluster operator is truncated at the single-
and double-excitations levels.
In the current dibaryon study, the system is described
by the single-particle excitations by
introducing the relative coordinate between $N$ and $\Omega$.

For example, retaining only the first excitation term
$T_1=t_{01} (a_1^\dagger a_0 - a_0^\dagger a_1)$
in Eq.\,(\ref{eqn:T}) 
and using the Jordan-Wigner transformation, 
we have the unitary operator $U$ as by taking $t_{01}=\theta/2$
\begin{align}
U(2) = e^{ \frac{i}{4} \theta (Y_0 X_1- X_0 Y_1) } ,
\label{eqn:U2}
\end{align}
written by the Pauli matrices $X$ and $Y$.
By taking the qubit basis as 
$| q_0 q_1 \rangle = | 00 \rangle,\ | 01 \rangle,\ | 10 \rangle,\ | 11 \rangle$,
we have the matrix form of $U(2)$ as
\begin{align}
U(2) = \left( 
\begin{matrix}
   1 & 0                     & 0                    & 0 \\
   0 &  \cos\frac{\theta}{2} & \sin\frac{\theta}{2} & 0 \\
   0 & -\sin\frac{\theta}{2} & \cos\frac{\theta}{2} & 0 \\
   0 & 0                     & 0                    & 1 
\end{matrix}
\right) ,
\label{eqn:U2-matrix}
\end{align}

In addition to the excitation from orbital 0 to orbital 1, 
we may include the single-particle excitation from orbital 0 
to orbital 2 as 
$T_2=t_{01} (a_1^\dagger a_0 - a_0^\dagger a_1)
    +t_{02} (a_2^\dagger a_0 - a_0^\dagger a_2)$.
The resulting three-qubit unitary operator contains
two independent single-excitation amplitudes given by
the parameters $\eta$ and $\theta$,
the operator is written by the Pauli matrices $X$, $Y$, $Z$ as
\begin{align}
 U(3) & = e ^{  \frac{i}{2} \eta (Y_0 X_1 - X_0 Y_1 ) 
                    +\frac{i}{4} \theta (Y_0 Z_1 X_2 - X_0 Z_1 Y_2 ) } ,
\label{eqn:U3}
\end{align}
where $\theta$ and $\eta$ are the variational parameters
determined by the numerical analysis.
In the two-qubit calculations with $U(2)$ in Eq.\,(\ref{eqn:U2}),
there is one parameter, and there are two parameters 
in the three-qubit calculations with $U(3)$ in Eq.\,(\ref{eqn:U3}).
According to the Baker-Campbell-Hausdorff formula,
the product of two exponential operators is given by
\begin{align}
 e^{A}e^{B}
 = e^{  A+ B +\frac{1}{2}[A,B] +\cdots } , \ \ 
A=\frac{i}{2} \eta (Y_0 X_1 - X_0 Y_1 ) , \ \ 
B=\frac{i}{4} \theta (Y_0 Z_1 X_2 - X_0 Z_1 Y_2 )  .
\label{eqn:BCH}
\end{align}
We may note that the first commutation term $[A,B]$
vanishes if it is operated on the state $| 1 00 \rangle$
[$\,(X_1 Y_2 - Y_1 X_2) | 1 00 \rangle =0\,$]
as the operation in the 3-qubit quantum circuit shown later
in Sec.\,\ref{3-qubit circuit}.
In this work, the operator $U(3)$ is approximated 
by the first-order Trotter decomposition as
\begin{align}
U(3)  \simeq U(3)_{\text{Trotter}}=
e^ {\frac{i}{2} \eta (Y_0 X_1  - X_0 Y_1 ) }
e^ {\frac{i}{4} \theta (Y_0 Z_1 X_2 - X_0 Z_1 Y_2 ) },
\label{eqn:U3-2}
\end{align}
which means that the higher-order commutation terms 
($[A,[A,B]]$, $[B,[A,B]]$, $\cdots$) are neglected. 
In the same way with Eq.\,(\ref{eqn:U2-matrix}), the $\eta$ term
is $e^{\frac{i}{2} \eta (Y_0 X_1  - X_0 Y_1 ) }$ given by
the same equation by the replacement $\theta/2 \to\eta$.
Then, considering the identity matrix for the 2 state, we have
the matrix form 
\begin{align}
e^{\frac{i}{2} \eta (Y_0 X_1  - X_0 Y_1 ) } I_2
= \left( 
\begin{matrix}
   1        & 0        & 0        & 0          &
   0        & 0        & 0        & 0          \\
   0        & 1        & 0        & 0          &
   0        & 0        & 0        & 0          \\
   0        & 0        & \cos\eta & 0          &
   \sin\eta & 0        & 0        & 0          \\
   0        & 0        & 0        & \cos\eta   &
   0        & \sin\eta & 0        & 0          \\
   0        & 0        & -\sin\eta & 0          &
   \cos\eta & 0        & 0        & 0          \\
   0        & 0        & 0        & -\sin\eta   &
   0        & \cos\eta & 0        & 0          \\
   0        & 0        & 0        & 0          &
   0        & 0        & 1        & 0          \\
   0        & 0        & 0        & 0          &
   0        & 0        & 0        & 1          \\
\end{matrix}
\right) ,
\label{eqn:eta-matrix}
\end{align}
by taking the qubit basis as
$| q_0 q_1 q_2 \rangle 
= | 000 \rangle,\ | 001 \rangle,\ | 010 \rangle,\ | 011 \rangle,
  | 100 \rangle,\ | 101 \rangle,\ | 110 \rangle,\ | 111 \rangle$.
The second exponential 
$e^{\frac{i}{2} \theta (Y_0 Z_1 X_2 - X_0 Z_1 Y_2 )}$
in Eq.\,(\ref{eqn:U3-2}) is given by the multiplication of two exponentials
because the commutation between the two term vanish,
and it becomes
\begin{align}
e^{\frac{i}{4} \theta (Y_0 Z_1 X_2 - X_0 Z_1 Y_2 )}
& =e^{\frac{i}{4} \theta Y_0 Z_1 X_2}
 e^{-\frac{i}{4} \theta X_0 Z_1 Y_2} 
\nonumber \\
& = \left ( \cos\frac{\theta}{4}I + i\sin\frac{\theta}{4} Y_0 Z_1 X_2 \right )
    \left ( \cos\frac{\theta}{4}I - i\sin\frac{\theta}{4} X_0 Z_1 Y_2 \right )
\nonumber \\
& = \cos^2 \frac{\theta}{4} I + \sin^2 \frac{\theta}{4} Z_0 I_1 Z_2 
    + i \sin\frac{\theta}{4} \cos\frac{\theta}{4} (Y_0 Z_1 X_2 - X_0 Z_1 Y_2).
\end{align}
This is written in the matrix form as
\begin{align}
e^{\frac{i}{4} \theta (Y_0 Z_1 X_2 - X_0 Z_1 Y_2 )}
= \left( 
\begin{matrix}
   1           & 0            & 0            & 0           &
   0           & 0            & 0            & 0           \\
   0           & \cos\thetat  & 0            & 0           &
   \sin\thetat & 0            & 0            & 0           \\
   0           & 0            & 1            & 0           &
   0           & 0            & 0            & 0           \\
   0           & 0            & 0            & \cos\thetat &
   0           & 0            & -\sin\thetat & 0           \\
   0           & -\sin\thetat & 0            & 0           &
   \cos\thetat & 0            & 0            & 0           \\
   0           & 0            & 0            & 0           &
   0           & 1            & 0            & 0           \\
   0           & 0            & 0            & \sin\thetat &
   0           & 0            & \cos\thetat  & 0           \\
   0           & 0            & 0            & 0           &
   0           & 0            & 0            & 1           \\
\end{matrix}
\right) .
\label{eqn:theta-matrix}
\end{align}
From Eqs.\,(\ref{eqn:eta-matrix}) and (\ref{eqn:theta-matrix}),
the 3-qubit operator of Eq.\,(\ref{eqn:U3-2}) becomes
\begin{align}
\hspace{-0.00cm}
U(3)_{\text{Trotter}}  =
\left( 
\begin{matrix}
   1                   & 0                    & 0                    & 0                    &
   0                   & 0                    & 0                    & 0                    \\
   0                   & \cos\thetat          & 0                    & 0                    &
   \sin\thetat         & 0                    & 0                    & 0                    \\
   0                   & -\sin\eta\sin\thetat & \cos\eta            & 0                    &
   \sin\eta\cos\thetat & 0                    & 0                    & 0                    \\
   0                   & 0                    & 0                    & \cos\eta\cos\thetat  &
   0                   & \sin\eta             & -\cos\eta\sin\thetat & 0                    \\
   0                   & -\cos\eta\sin\thetat & -\sin\eta            & 0                    &
   \cos\eta\cos\thetat & 0                    & 0                     & 0                    \\
   0                   & 0                    & 0                     & -\sin\eta\cos\thetat &
   0                   & \cos\eta             & \sin\eta\sin\thetat   & 0                    \\
   0                   & 0                    & 0                     & \sin\thetat          &
   0                   & 0                    & \cos\thetat           & 0                    \\
   0                   & 0                    & 0                     & 0                    &
   0                   & 0                    & 0                     & 1                    \\
\end{matrix}
\right) .
\label{eqn:U3-3}
\end{align}
Here, the operator of the right-hand side operates first, namely
$e^A e^B |\psi \rangle = e^A ( e^B |\psi \rangle)$.

\subsection{Two-qubit quantum circuit}
\label{2-qubit circuit}

\begin{wrapfigure}[7]{r}{0.40\textwidth}
\vspace{-0.85cm}
\begin{center}
   \includegraphics[width=5.0cm]{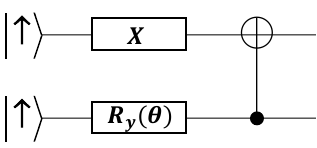}
\end{center}
\vspace{-0.3cm}
\caption{Quantum circuit for a 2-qubit operation.}
\label{fig:2-qubit-calculations}
\end{wrapfigure}

The unitary operator $U(2)$ in Eq.\,(\ref{eqn:U2-matrix}) produces the mixing
of the two states $| 10 \rangle$ and $| 01 \rangle$.
with the mixing angle $\theta$. 
This operation is simulated by the two-qubit quantum circuit shown 
in Fig.\,\ref{fig:2-qubit-calculations}.
Let us take the initial states as $ \left | \, 00  \, \right. \rangle$.
The Pauli-$X$ gate $X(0)$ is applied for the qubit 0 to reverse the spin,
the $Y$-rotation $R_y (\theta)$ is applied to the qubit 1 
with the angle $\theta$ around the $y$-axis,
and finally the CNOT gate is applied to create an entangled state
between the two qubits by reversing the qubit-0 spin depending 
on the qubit-1 state.
We assigned a parameter $\theta$ for this quantum-circuit operation
to create a variational state.
The actual quantum-circuit calculation is the following.
The initial 2-qubit state is taken as 
$| \uparrow \uparrow \rangle = | 00 \rangle$.
The $X_0$ is applied for the 0-th qubit to obtain $ X_0 | 0 0 \rangle = | 1 0 \rangle$.
The rotation of $\theta$ around the $y$-axis is taken for the 1-qubit by
\begin{align}
R_{y} (\theta)_1 = e^{-i\theta Y_1/2} = \left( 
\begin{matrix}
   \cos\frac{\theta}{2} & -\sin\frac{\theta}{2}   \\
   \sin\frac{\theta}{2} &  \cos\frac{\theta}{2} 
\end{matrix}
\right)_1 ,
\label{eqn:Ry1-X-operaton}
\end{align}
Therefore, if the initial state is $ | 0 0 \rangle$, these operations become
\begin{align}
R_{y} (\theta)_1 \, X_0 | 0 0 \rangle = \cos\frac{\theta}{2} \, | 1 0 \rangle
                                   +\sin\frac{\theta}{2} \, | 1 1 \rangle
\label{eqn:Ry1-X-operaton-2}
\end{align}
Because of the CNOT operation with the control-qubit 1 and the target-qubit 0,
its operation is given by
\begin{align}
\text{CNOT}_{t=0,\ c=1}: 
       \ | 0 0 \rangle \rightarrow | 0 0 \rangle , \ 
       \ | 0 1 \rangle \rightarrow | 1 1 \rangle , \
       \ | 1 0 \rangle \rightarrow | 1 0 \rangle , \
       \ | 1 1 \rangle \rightarrow | 0 1 \rangle ,
\label{eqn:CNOT(t=0,c=1)}
\end{align}
where subscripts $t$ and $c$ indicates target and control, respectively.
Then, after these three operations, we have
\begin{align}
\text{CNOT}_{t=0,\ c=1} \, R_{y} (\theta)_1 \, X_0 \, | 0 0 \rangle 
    = \cos\frac{\theta}{2} \, | 1 0 \rangle
     +\sin\frac{\theta}{2} \, | 0 1 \rangle
     \text{\ by quantum circuit},
\label{eqn:CNTL-Ry1-X-operaton-2}
\end{align}
which corresponds to the quantum-circuit simulation of the operator
$U(2)$ in Eq.\,(\ref{eqn:U2-matrix}).
In fact, using Eq.\,(\ref{eqn:U2-matrix}), we obtain
\begin{align}
\! \! \! 
U(2) X_0 | 00 \rangle = 
\left( 
\begin{matrix}
   1 & 0                     & 0                    & 0 \\
   0 &  \cos\frac{\theta}{2} & \sin\frac{\theta}{2} & 0 \\
   0 & -\sin\frac{\theta}{2} & \cos\frac{\theta}{2} & 0 \\
   0 & 0                     & 0                    & 1 
\end{matrix}
\right) 
\left( 
\begin{matrix}
   0 \\
   0 \\
   1 \\
   0 
\end{matrix}
\right) 
= \cos\frac{\theta}{2} | 10 \rangle  + \sin\frac{\theta}{2} | 01 \rangle 
\text{\ by operator $U(2)$},
\label{eqn:U2-matrix-2}
\end{align}
where 
\begin{align}
X_0 | 00 \rangle = | 10 \rangle = 
\left( 
\begin{matrix}
   0 \\
   0 \\
   1 \\
   0 
\end{matrix}
\right) 
,
\label{eqn:10}
\end{align}
The operation result of Eq.\,(\ref{eqn:CNOT(t=0,c=1)}) by 
the 2-qubit quantum circuit agrees with Eq.\,(\ref{eqn:U2-matrix-2})
by the operation of unitary operator $U(2)$.

\subsection{Three-qubit quantum circuit}
\label{3-qubit circuit}

\begin{wrapfigure}[8]{r}{0.50\textwidth}
\vspace{-0.7cm}
\begin{center}
   \includegraphics[width=7.5cm]{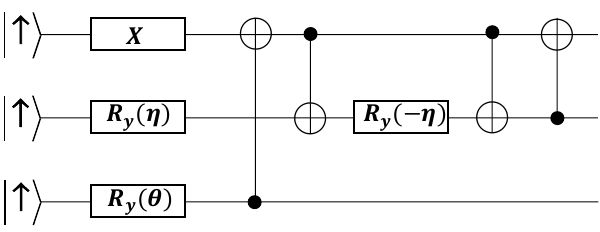}
\end{center}
\vspace{-0.3cm}
\caption{Quantum circuit for a 3-qubit operation.}
\label{fig:3-qubit-calculations}
\end{wrapfigure}

In the three-qubit case,
the operator $U(3)_{\text{Trotter}}$ of Eq.\,(\ref{eqn:U3-2})
is simulated by the three-qubit circuit as shown 
in Fig.\,\ref{fig:3-qubit-calculations} 
\cite{Dumitrescu-2018,Gallimore-2023}.
Here, there are two parameters $\theta$ and $\eta$, which are 
determined by the variational method.
The rotation $\theta$ ($\eta$ or $-\eta$) around the $y$-axis is 
applied to the qubit 2 (qubit 1), and CNOT gates are 
for creating entangled states between 0 and 2 qubits 
and 0 and 1 ones.
Using the rotation matrix of Eq.\,(\ref{eqn:Ry1-X-operaton}), we have
\begin{align}
R_{y} (-\eta)_1 | 0 \rangle_1 & = \cos\frac{\eta}{2} \, | 0 \rangle_1
                                   -\sin\frac{\eta}{2} \, | 1 \rangle_1
\nonumber \\
R_{y} (-\eta)_1 | 1 \rangle_1 & = \sin\frac{\eta}{2} \, | 0 \rangle_1
                                   +\cos\frac{\eta}{2} \, | 1 \rangle_1 .
\label{eqn:Ry-eta-rotation}
\end{align}
Noting these relations, the 3-qubit quantum-circuit operation of 
Fig.\,\ref{fig:3-qubit-calculations} becomes
\begin{align}
&
\text{CNOT}_{t=0,c=1} \, \text{CNOT}_{t=1,c=0} \, R_{y} (-\eta)_1 \,
\text{CNOT}_{t=1,c=0} \, \text{CNOT}_{t=0,c=2} \, R_{y} (\theta)_2 \,
R_{y} (\eta)_1 X_0 | 000 \rangle
\nonumber \\
& \hspace{1.0cm}
= \sin\thetat \, | 001 \rangle  + \cos\thetat \sin\eta \, | 010 \rangle 
+ \cos\thetat \cos\eta \, | 100 \rangle .
\label{eqn:3-qubit-operation}
\end{align}
On the other hand, from the operator matrix of Eq.\,(\ref{eqn:U3-3})
and the 3-qubit state
\begin{align}
X_0 | 000 \rangle = | 100 \rangle = 
\left( 
\begin{matrix}
   0 \\
   0 \\
   0 \\
   0 \\
   1 \\
   0 \\
   0 \\
   0 
\end{matrix}
\right) 
,
\label{eqn:100}
\end{align}
the operation $U(3)_{\text{Trotter}}$ on this state becomes
\begin{align}
U(3)_{\text{Trotter}} X_0 | 000 \rangle
= \sin\thetat \, | 001 \rangle + \cos\thetat \sin\eta \, | 010 \rangle 
+ \cos\thetat \cos\eta \, | 100 \rangle , 
\label{eqn:U3-matrix-operation}
\end{align}
which agrees completely with the 3-qubit quantum-circuit operation 
of Eq.\,(\ref{eqn:3-qubit-operation}).
Therefore, the quantum circuit of Fig.\,\ref{fig:3-qubit-calculations}
is an appropriate one which reflects the unitary coupled cluster method
with the Trotter approximation for the state $X_0 | 000 \rangle$.

\section{Analysis results by blueqat and Qiskit}
\label{results}

The $N\Omega$ energies are calculated by using 
the Hamiltonians $H(2)$ and $H(3)$ in Eqs.\,(\ref{eqn:H2}) 
and (\ref{eqn:H3}) together with the UCC wave function
in Eq.\,(\ref{eqn:UCC}).
Considering the current noisy intermediate-scale quantum 
devices for quantum computations, we use the VQE
\cite{Tilly-2022}
by combining calculations of a classical computer 
and quantum-computer \cite{NielsenChuang-2010} simulators.
In our numerical analysis, the matrix elements $\langle n | T+V | m \rangle$ 
in Eqs.\,(\ref{eqn:H2}) and (\ref{eqn:H3})
are calculated by the classical computer
and the Pauli spin parts are calculated
by two quantum-computer simulators, blueqat \cite{blueqat} 
and Qiskit \cite{qiskit}. The ground state energies, 
namely the binding energies of $n\Omega^-$ and $p\Omega^-$, 
are calculated by minimizing the energies
with the variational parameters. 

In the quantum-computer simulator calculations on the spin-matrix elements,
there are $X$ and $Y$ operations in addition to $Z$. 
For example, in order to operate $X$ to the state of $z$-coordinate basis,
one first rotates the axis around $y$ by operating the rotation gate 
$R_y(-\pi/2)$ on the quantum bit for which $X$ is operated, so that
the $x$-axis become the direction along $z$. 
This rotation could be done also by the Hadamard gate $H_d$.
In the same way, for the operator $Y$, one operates
the rotation gate $R_x(\pi/2)$. 
In this way, the expectation values 
$M (\theta)$ and $M (\theta,\eta)$
of the spin terms in $H(2)$ and $H(3)$
in Eqs.\,(\ref{eqn:H2}) and (\ref{eqn:H3})
can be calculated as the function of the parameter
($\theta$ in $H(2)$ or the parameters $\theta$ and $\eta$ in $H(3)$
by counting the odd and even numbers of state 1, $N_e$ and $N_o$, 
as \cite{spin-matrix}
\begin{align}
M (\theta)\ \text{or}\ M (\theta,\eta)
= \frac{N_e -N_o}{N_e + N_o} .
\label{eqn:spin-expectation}
\end{align}
For example, this equation is understood for the expectation value
of $Z_0 Z_1$ in the 2-qubit case as follows.
Let us take the two-qubit state 
\begin{align}
| \psi \rangle = c_{00} | 00 \rangle + c_{01} | 01 \rangle
               + c_{10} | 10 \rangle + c_{11} | 11 \rangle .
\label{eqn:two-qubit-state}
\end{align}
Then, operating $Z_0 Z_1$ on each state, we have
\begin{align}
Z_0 Z_1 | 00 \rangle = | 00 \rangle, \ \ 
Z_0 Z_1 | 01 \rangle = - | 01 \rangle, \ \ 
Z_0 Z_1 | 10 \rangle = - | 10 \rangle, \ \ 
Z_0 Z_1 | 11 \rangle = | 11 \rangle.
\label{eqn:Z0Z1-operation}
\end{align}
Then, the spin matrix element is expressed by the coefficients $c_{ij}$ as
\begin{align}
\langle \psi | Z_0 Z_1 | \psi \rangle 
   = | c_{00} |^2 - | c_{01} |^2 - | c_{10} |^2 + | c_{11} |^2 ,
\label{eqn:Z0Z1-matrix-element}
\end{align}
which is the even-odd number ratio of Eq.\,(\ref{eqn:spin-expectation}).
By noting the aformentioned rotations around the $y$ and $x$ axes,
the matrix elements of other operators including $X$ and $Y$
are given by the same equation (\ref{eqn:spin-expectation}).
This even-odd counting relation is the same also for the 3-qubit case.
Combining the calculations of 
$\langle \, n \, | \, T+V \, | \, m \, \rangle$ by a classical computer
and the spin expectation values by the simulators of the quantum computer,
we finally obtain the expectation values $E$ for $H_2 (\theta)$ 
and $H_3 (\theta,\eta)$.

\begin{figure}[h]
\centering
\begin{minipage}[c]{0.48\textwidth}
 \vspace{-0.20cm}
\begin{center}
   \includegraphics[width=7.0cm]{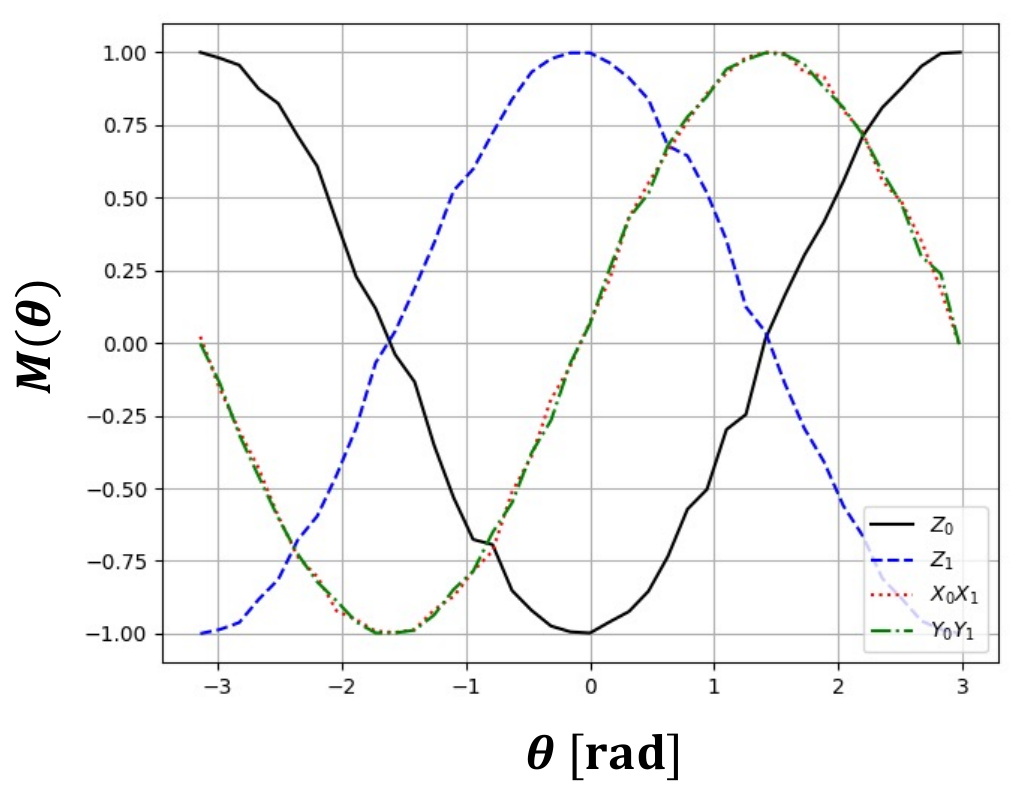}
\end{center}
\vspace{-0.30cm}
\caption{Expectation values of spin terms as the function of
the variational parameter $\theta$ in the 2-qubit calculation
of the balueqat simulator.
As an example, $\omega=1.5$ MeV is taken for the $n\Omega$ dibaryon}
\label{fig:2-qubit-spin-expectation}
\end{minipage}
\hspace{+0.30cm}
\begin{minipage}[c]{0.48\textwidth}
\vspace{-0.10cm}
\begin{center}
   \includegraphics[width=7.0cm]{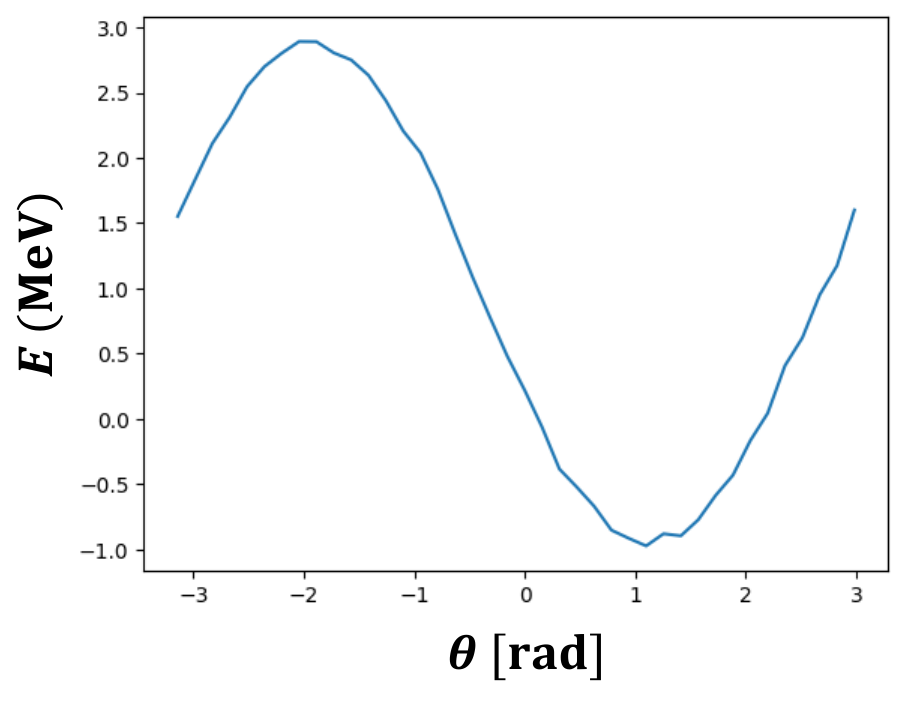}
\end{center}
\vspace{-0.30cm}
\caption{The energy $E$ as the function of the variational 
parameter $\theta$ for $\omega=1.5$ MeV and the $n\Omega$ dibaryon 
in the 2-qubit calculation of the balueqat simulator.
The minimum point is determined for the dibaryon energy E.}
\label{fig:2-qubit-variational}
\end{minipage}
\vspace{-0.60cm}
\end{figure}

\vfill\eject

\begin{wrapfigure}[19]{r}{0.48\textwidth}
 \vspace{+0.10cm} 
\begin{center}
   \includegraphics[width=7.2cm]{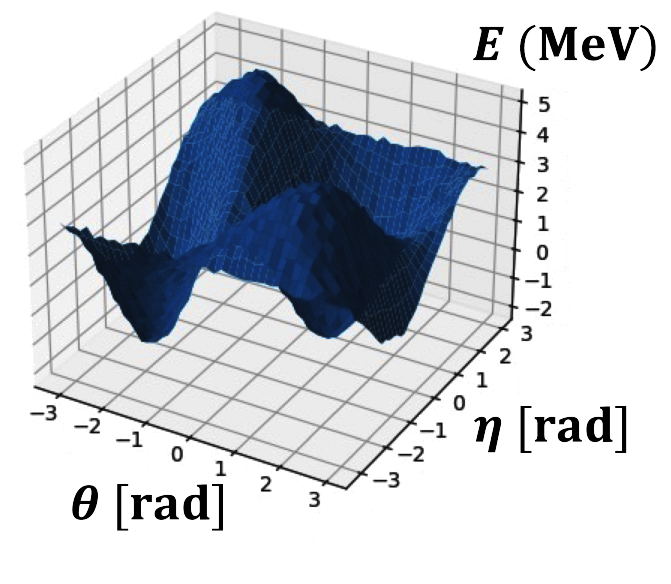}
\end{center}
\vspace{-0.7cm}
\caption{The energy $E$ as the function of 
the variational parameters $\theta$ and $\eta$ for $\omega=1.5$ MeV 
and the $n\Omega$ dibaryon in the 3-qubit calculation 
of the balueqat simulator.
The minimum point is determined for the dibaryon energy $E$.}
\label{fig:3-qubit-variational}
\vspace{-0.00cm}
\end{wrapfigure}

The expectation values of the spin terms $Z_0$, $Z_1$, $X_0 X_1$, $Y_0 Y_1$,
which exist in $H_2$ of Eq.\,(\ref{eqn:H2}),
are shown in Fig.\,\ref{fig:2-qubit-spin-expectation} for the 2-qubit calculation
as the function of the variational parameter $\theta$
for the $n \Omega^-$ bound system with the oscillator frequency $\omega=1.5$ MeV
and 1000 shots in the bluequat simulator.
The values are oscillatory with different phases as the function of $\theta$.
Using these values together with the matrix elements 
$\langle \, n \, | \, T+V \, | \, m \, \rangle$,
we obtain the $n\Omega^-$ energy $E$ as the function of $\theta$
in Fig.\,\ref{fig:2-qubit-variational}.
Then, the $N\Omega$ mass and the binging energy $B$ are given by
\begin{align}
m_{N\Omega} & = m_N + m_\Omega +E ,
\nonumber \\
B & = - E .
\label{eqn:Nomega-mass}
\end{align}
In this case, the minimum energy is calculated as $-0.974$ MeV
in Fig.\,\ref{fig:2-qubit-variational}.
Repeating this calculation ten times, we obtain the binging energy 
$0.978 \pm 0.015$ MeV at $\omega=1.5$ MeV.
In the 3-qubit case, the energy $E$ is shown as the function
of $\theta$ and $\eta$ in Fig.\,\ref{fig:3-qubit-variational},
and the energy minimum is $-2.294$ MeV in this figure.
The same calculation is repeated 10 times to obtain the binding energy
$2.281 \pm 0.042$ MeV at $\omega=1.5$ MeV.
All the results in Figs.\,\ref{fig:2-qubit-spin-expectation},
\ref{fig:2-qubit-variational}, and \ref{fig:3-qubit-variational}
were obtained by using the simulator blueqat
for the $n\Omega^-$ system at $\omega=1.5$ MeV.
The same calculations are done by using the IBM simulator Qiskit.

\begin{figure}[t]
\vspace{-0.40cm}
\begin{center}
   \includegraphics[width=10.0cm]{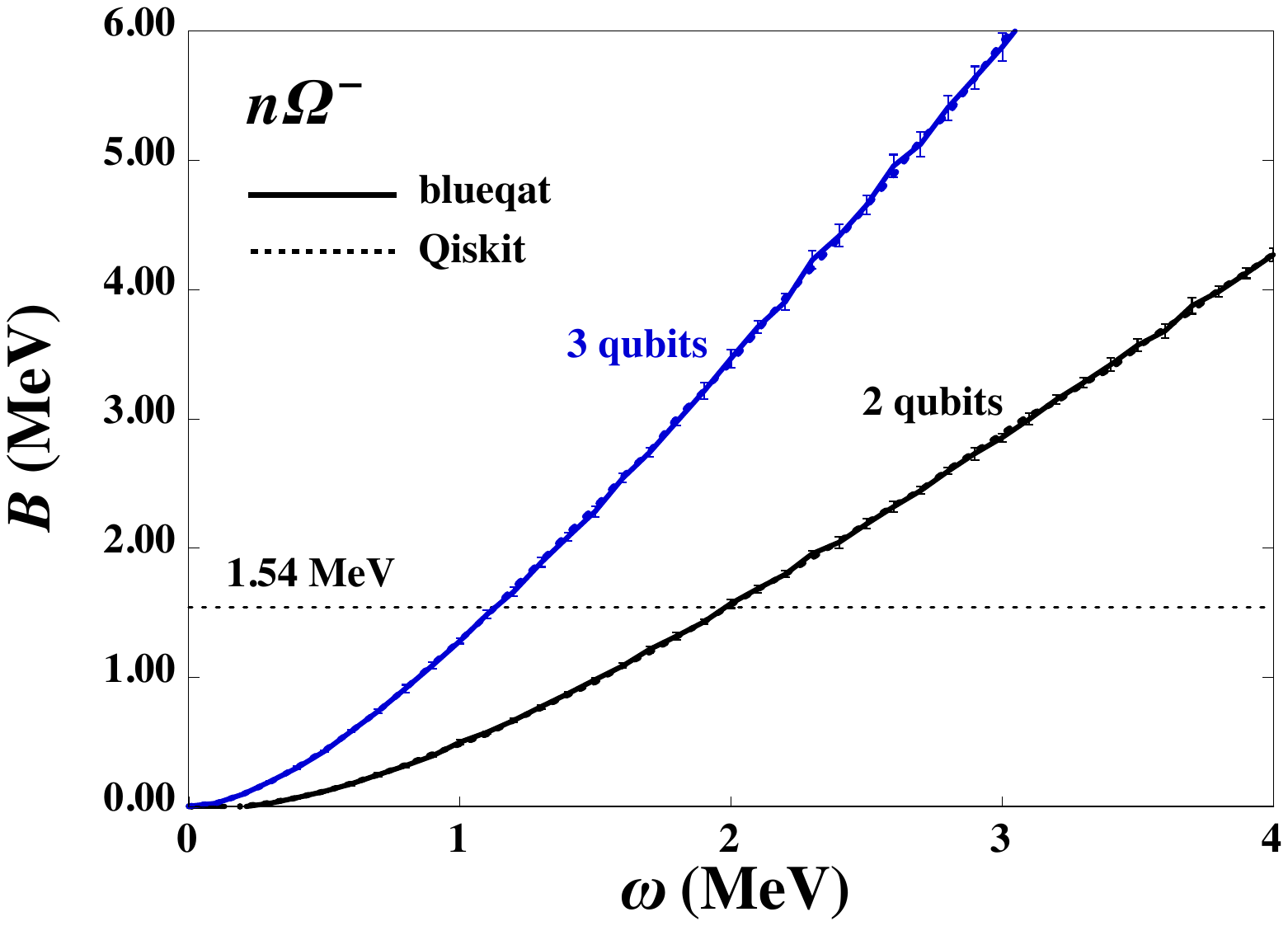}
\end{center}
\vspace{-0.6cm}
\captionof{figure}{Calculated binding energies of the $n\Omega^-$ system 
as the function of the oscillator frequency $\omega$ in MeV by the
2- and 3-qubit VQE methods. Two simulators blueqat and Qiskit are used,
and the errors of the blueqat calculations are shown by error bars.
The Qiskit erros are similar, so that they are not shown. The expected
binding energy is 1.54 MeV.}
\label{fig:nOmega-B}
\vspace{-0.50cm}
\end{figure}

\begin{figure}[t]
\vspace{-0.00cm}
\begin{center}
   \includegraphics[width=10.0cm]{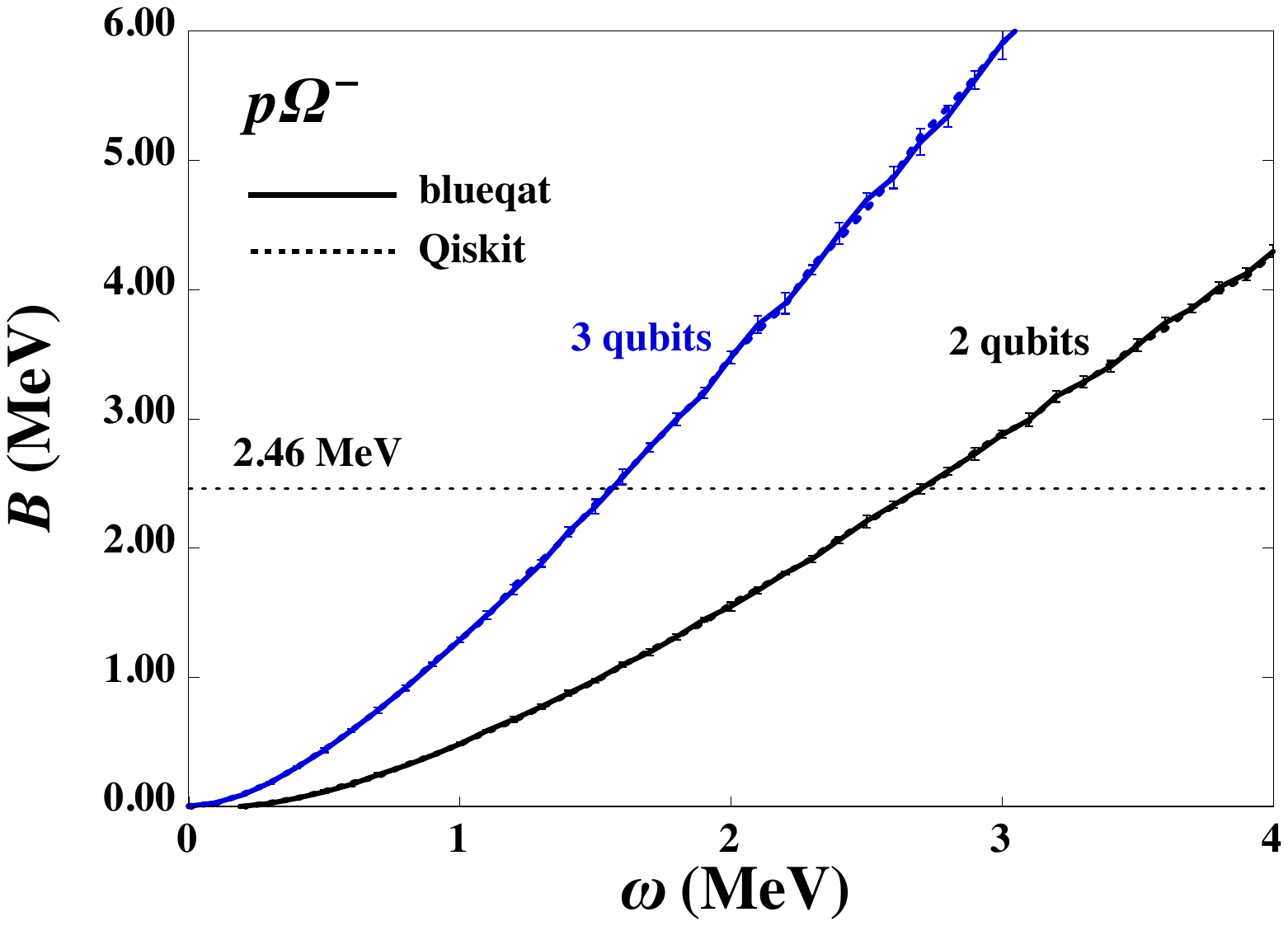}
\end{center}
\vspace{-0.6cm}
\captionof{figure}{Calculated binding energies of the $p\Omega^-$ system 
as the function of the oscillator frequency $\omega$ in MeV by the
2- and 3-qubit VQE methods. Two simulators blueqat and Qiskit are used,
and the errors of the blueqat calculations are shown by error bars.
The Qiskit erros are similar, so that they are not shown. The expected
binding energy is 2.46 MeV.}
\label{fig:pOmega-B}
\vspace{-0.50cm}
\end{figure}

Then, the same calculations are done for $n\Omega^-$
by varying the oscillator frequency
$\omega$ from 0.001 to 4 GeV and the results are plotted 
in Fig.\,\ref{fig:nOmega-B}. The blueqat results are shown
by the solid curves together with errors at scattered points.
In the same way, the results are shown by dashed curved 
for the Qiskit, for which error estimataes are similar and
they are not shown in the figure. Two simulator results are almost
the same. Using the lattice-estimate
for the $n\Omega^-$ potential in Eq.\,(\ref{eqn:vr}),
the binding energy 1.54 MeV should be obtained in principle.
It is possible to reproduce this value by selecting the constant
$\omega$ in the range of 1--2 MeV according to Fig.\,\ref{fig:nOmega-B}.

Next, the same calculations are done by turning on the Coulomb interaction
in Eq.\,(\ref{eqn:vr}) for the $p\Omega^-$ system.
In the same way, the binding energies of $p\Omega^-$ are calculated
by 2- and 3-qubit methods with the blueqat and Qiskit simulators
as the function of $\omega$. The obtained energies are shown 
in Fig.\,\ref{fig:pOmega-B}. We supposed to obtain 2.46 MeV binding energy,
and it is attained by taking the $\omega$ value as 1.5--2.7 MeV.

From these analyses, we find that $N\Omega$ bound states could be analyzed
by quantum computers in the VQE method with the harmonic-oscillator wave
functions if an appropriate choice of the oscillator frequency $\omega$ is made.
However, the obtained binding energies depends much on 
the oscillator frequency $\omega$ and the number of qubits,
which indicates that further improvements are necessary on the analysis method.

\section{Summary}
\label{summary}

The $N\Omega$ dibaryons $n\Omega^-$ and $p\Omega^-$ were investigated
by the quantum-computation method using the VQE method
with the 2-qubit or 3-qubit quantum circuit and
the harmonic-oscillator wave functions.
This work is intended to test this standard method 
for molecular exotic hadrons by taking the $N\Omega$ dibaryons.
The variational parameters were given in the wave functions of the UCC method.
Their binding energies were calculated as the function of 
the oscillator frequency $\omega$ from 0.001 to 4 MeV.
If it is taken in the range 1--3 MeV, the appropriate binding energies
are obtained. However, because the obtained energies depend much on
$\omega$ and the number of quantum qubits, there should be an independent way
to fix $\omega$ and future improvements are necessary in the analysis method.
For example, it may be necessary to investigate an independent way for selecting
the oscillator frequency and systematic convergence studies
by increasing the basis dimensions to establish this quantum-computing method.

\section*{Acknowledgements}
The work was partially supported by the Japan Society for the Promotion 
of Science (JSPS) Grants-in-Aid for Scientific Research (KAKENHI) 
Grant Number 24K07026.
The author thanks discussions with students of the Japan Women's University,
K. Hashimoto, R. Matsumoto, T. Ohashi, R. Sakashita, and M. Shiroshita
on quantum computations. 
He thanks K. Aoki and S. Sawada on the J-PARC experiment.



\end{document}